\documentclass[a4paper,fleqn]{cas-sc}

\usepackage[authoryear,longnamesfirst]{natbib}
\usepackage{lineno}
\usepackage{graphicx,subfigure,float}
\usepackage[utf8]{inputenc}

\def\tsc#1{\csdef{#1}{\textsc{\lowercase{#1}}\xspace}}
\tsc{WGM}
\tsc{QE}

\begin{document}
\let\WriteBookmarks\relax
\def\floatpagepagefraction{1}
\def\textpagefraction{.001}

\shorttitle{}    

\shortauthors{}  

\title [mode = title]{Performance of an Injection-Molded Light Concentrator for the Jinping Neutrino Experiment} 
\affiliation[1]{organization={Institute of Frontier and Interdisciplinary Science, Shandong University},
                city={Qingdao},
                postcode={266237},
                country={China}}

\affiliation[2]{organization={School of Nuclear Science and Technology \& MOE Frontiers Science Center for Rare Isotopes, Lanzhou University},
                city={Lanzhou},
                citysep={},
                postcode={730000},
                country={China}}

\affiliation[3]{organization={Department of Engineering Physics \& Center for High Energy Physics, Tsinghua University},
                city={Beijing},
                citysep={},
                postcode={100084},
                country={China}}

\affiliation[4]{organization={Key Laboratory of Particle \& Radiation Imaging (Tsinghua University), Ministry of Education},
                country={China}}

\affiliation[5]{organization={School of Physics, Nankai University},
                city={Tianjin},
                citysep={},
                postcode={300071},
                country={China}}

\affiliation[6]{organization={School of Physics \& Electronics, Hunan University},
                city={Changsha},
                citysep={},
                postcode={410082},
                country={China}}

\affiliation[7]{organization={School of Physical Sciences, University of Chinese Academy of Sciences},
                addressline={No. 1 Yanqihu East Road, Huairou District},
                city={Beijing},
                citysep={},
                postcode={101408},
                country={China}}

\affiliation[8]{organization={School of Physics, Nanjing University},
                city={Nanjing},
                citysep={},
                postcode={210093},
                country={China}}

\affiliation[9]{organization={School of Advanced Interdisciplinary Sciences, University of Chinese Academy of Sciences},
                addressline={No. 1 Yanqihu East Road, Huairou District},
                city={Beijing},
                citysep={},
                postcode={101408},
                country={China}}

\author[1]{Conggao Kang}
\fnmark[1]
\author[1]{Fei Wang}
\fnmark[1]

\author[2]{Yuzi Yang}
\cormark[1]
\ead{yangyz18@tsinghua.org.cn}

\author[1]{Yang Zhang}
\cormark[1]
\ead{yangzhangsdu@email.sdu.edu.cn}

\author[3,4]{Shaomin Chen}

\author[3,4]{Haoyang Fu}
\author[3,4]{Guanghua Gong}
\author[5]{Xiangpan Ji}
\author[5]{Ce Jiang}
\author[3,4]{Jianmin Li}
\author[3,6]{Jinjing Li}
\author[3,4]{Bo Liang}
\author[3,4]{Ye Liang}
\author[3,4]{Ling Liu}
\author[7]{Qian Liu}
\author[2]{Shuo Ma}
\author[1]{Shuai Ouyang}
\author[8]{Ming Qi}
\author[3,4]{Haozhe Sun}
\author[7]{Jingbo Wang}
\author[7]{Xuanyou Wang}
\author[3,4]{Yapeng Wang}
\author[3,4]{Yuyi Wang}
\author[3,4]{Zhe Wang}
\author[3,4]{Changxu Wei}
\author[3,4]{Yiyang Wu}
\author[9]{Benda Xu}
\author[3,4]{Chuang Xu}
\author[3,4]{Tao Xue}
\author[3,4]{Haoyan Yang}
\author[3,4]{Bin Zhang}
\author[3,4]{Xinshun Zhang}
\author[3,4]{Zhicai Zhang}
\author[7]{Wangjun Zhao}
\author[7]{Yangheng Zheng}

\cortext[cor1]{Corresponding authors}

\fntext[1]{These authors contributed equally to this work.}

\begin{abstract}
The Jinping Neutrino Experiment (JNE) is designed to detect faint neutrino signals and proposes to deploy 3,000 8-inch GDB-6082 photomultiplier tubes (PMTs). Previously, JNE developed a custom light concentrator compatible with these PMTs. Prototypes of the concentrator were fabricated without molds, and their performance was experimentally characterized. In this paper, we present an improved version suitable for mass production. 
The improvements include a lightweight design, modularized mold production, the selection of low-background materials, a new reflective coating process, and lifetime estimation.
The concentration factor of the newly manufactured concentrator was evaluated in both air and water, and the device passed accelerated aging tests. Its light collection enhancement is consistent with that of the previous prototype version, demonstrating that these improvements enable large-scale deployment without compromising the concentration factor.
\end{abstract}



\begin{keywords}
\sep JNE \sep PMT \sep Light Concentrator 
\end{keywords}
\date{\today}
\maketitle

\section{Introduction}\label{sec:Introduction}
The Jinping Neutrino Experiment (JNE)~\cite{Jinping:2016iiq} is a next-generation solar neutrino experiment located at the China Jinping Underground Laboratory (CJPL)~\cite{Ma:2021uzi}. With a rock overburden about 2400 meters, CJPL has the world's lowest cosmic-ray muon flux~\cite{JNE:2024gov}, resulting in a low cosmogenic spallation background~\cite{JNE:2024gov, Super-Kamiokande:2015xra, KamLAND:2009zwo}, while its remoteness from nuclear power plants ensures a low reactor antineutrino background~\cite{Han:2026htw}. This ultra-low-background environment provides favorable conditions for detecting neutrinos and searching for dark matter~\cite{PandaX:2026,CDEX:2026, PandaX:2014mem}, and rare nuclear processes~\cite{Liu:2026fhl}. The physics objectives of JNE include the detection of solar neutrinos~\cite{solatnerJNE:2026}, geoneutrinos~\cite{Bellini:2013wsa,geoneuJNE:2026,Meng:2026avo}, and supernova neutrinos~\cite{DeGouvea:2020ang,wei2017discovery}, as well as searches for neutrinoless double-beta decay ($0\nu\beta\beta$)~\cite{Dolinski:2019nrj, Fu_2025}. 

\begin{figure}
    \centering
    \includegraphics[width=0.8\linewidth]{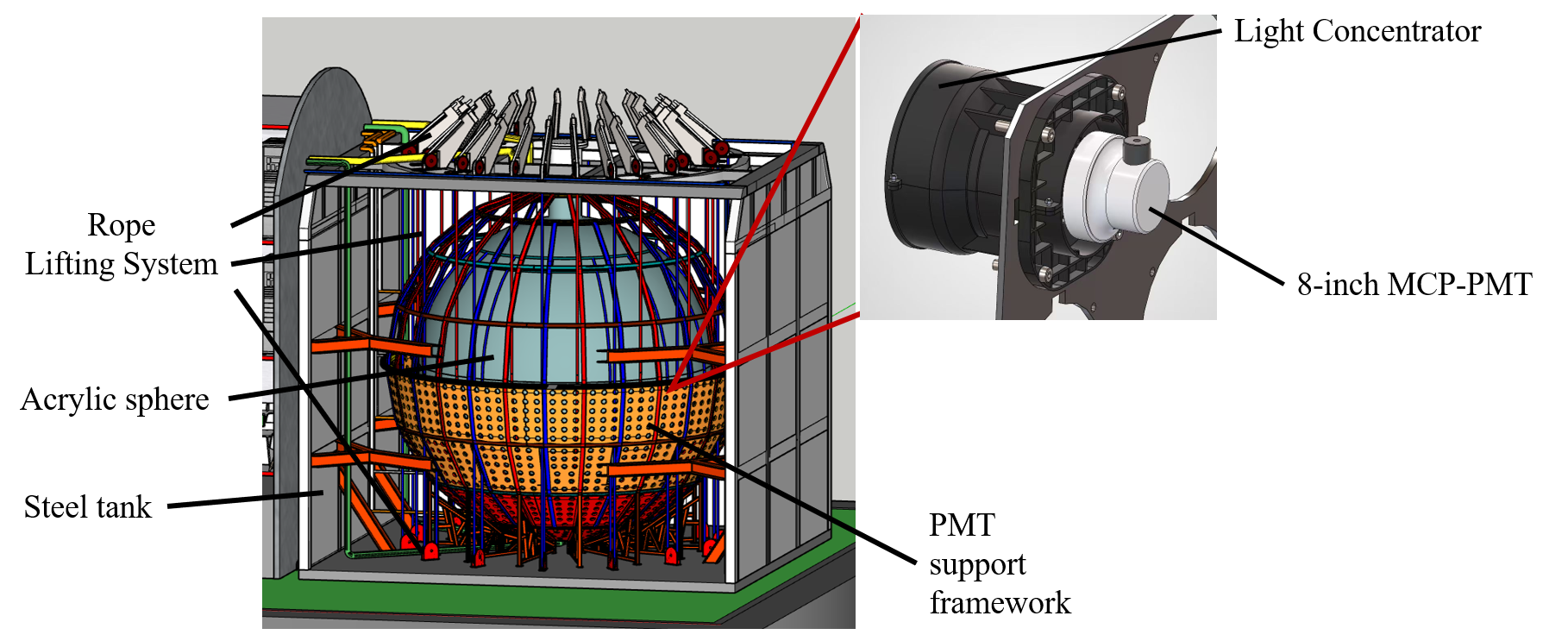}
    \caption{Schematic diagram of the JNE detector setup, showing the light concentrator securing the PMT to the support framework.}
    \label{fig:JNE}
\end{figure}

Fig.~\ref{fig:JNE} shows the structure of the JNE detector. A more detailed description is given in Ref.~\cite{Wang:2025JNE}. The acrylic sphere, approximately \(9.5~\mathrm{m}\) in diameter, is held at the center of the detector solely by a rope system~\cite{Liu:2025Plexiglass,Wang:2025creep,Wang:2025fatigue}. 
Approximately 3,000 photomultiplier tubes (PMTs), each equipped with a light concentrator, are mounted on a support grid surrounding the acrylic sphere~\cite{concentrator2025,Lin:2026steel}. The light concentrators improve photon collection and secure the PMTs to the grid. The entire assembly is housed in a steel tank filled with pure water, which provides a transparent medium for light propagation and shields the detector from external radioactivity.

JNE employs 8-inch microchannel plate (MCP) PMTs (GDB-6082) manufactured by North Night Vision Technology (NNVT)~\cite{Zhang:2023ued}, offering significant improvements in photon detection efficiency and single-photon energy resolution. The readout system, independently developed by Tsinghua University, features high-speed data acquisition and enhanced performance in dead-time management, baseline stability, multi-channel clock synchronization, and data transmission~\cite{YANG2027172214}. 

To further improve the detector's photon collection efficiency without increasing the number of PMTs, which is constrained by cost and practical considerations, the experiment proposes to equip each PMT with a light concentrator, a technology widely adopted in neutrino experiments~\cite{Lay:1996tp, SNO:2022qvw, Oberauer:2003ac}. Previous prototype studies have demonstrated the feasibility and effectiveness of this approach, achieving an increase in light collection efficiency of up to approximately 40\% under parallel light illumination, at a cost approximately one order of magnitude lower than that of a PMT. This enhancement is expected to improve the detector's energy resolution by approximately 15\%. Furthermore, the additional photon time spread introduced by the concentrator is only 0.3 ns, which is sufficiently small to preserve the discrimination between scintillation and Cherenkov light.


Nevertheless, several challenges and outstanding validation tasks remain for the concentrator, including weight reduction, scalable fabrication of the light bowl and peripheral mechanical structure, low-background qualification of materials, protection of the reflective coating, assessment of long-term operational lifetime, and validation of the enhanced light collection efficiency under water. To address these challenges, this work adopts a combined hollowed-out and rib-reinforced design to reduce the concentrator's weight and employs custom-designed injection molds to enable mass production of the light bowl and mechanical structure. Materials with low radioactive backgrounds, comparable to those used in the SNO experiment~\cite{Lay:1996tp,SNO:1999crp}, are selected. In addition, UV and SiO$_2$ protective coatings are evaluated for the reflective surface. Aging tests and underwater performance tests are conducted to assess the concentrator's long-term stability and verify its light concentration factor under the water-shield conditions. Together, these design choices and tests support the optimization and qualification of the concentrator. 

The remainder of this paper is organized as follows. Section~\ref{Improvement} describes the improvements to the concentrator and the determination of the relevant design parameters. Section~\ref{sec:facility} presents the experimental setup for measuring the light concentration factor and the corresponding measurement procedures. Section~\ref{sec:analysis} describes the data analysis and validates the concentrator's performance in both air and water. Finally, Section~\ref{sec:conclusion} contains the conclusions.

\section{Design Improvements to the Light Concentrator}\label{Improvement}


\subsection{Structural Optimization}
\label{sssc:Concentrator Production and Structural Optimization}
For a detector with a diameter of approximately 10 m, installing about 3,000 light concentrators would impose a considerable load on the PMT support structure as a whole and inevitably increase the radioactive background from materials, originating from both the concentrator material itself and the additional reinforcement structures added to bear this load.

\begin{figure}
    \centering
    \includegraphics[width=0.75\linewidth]{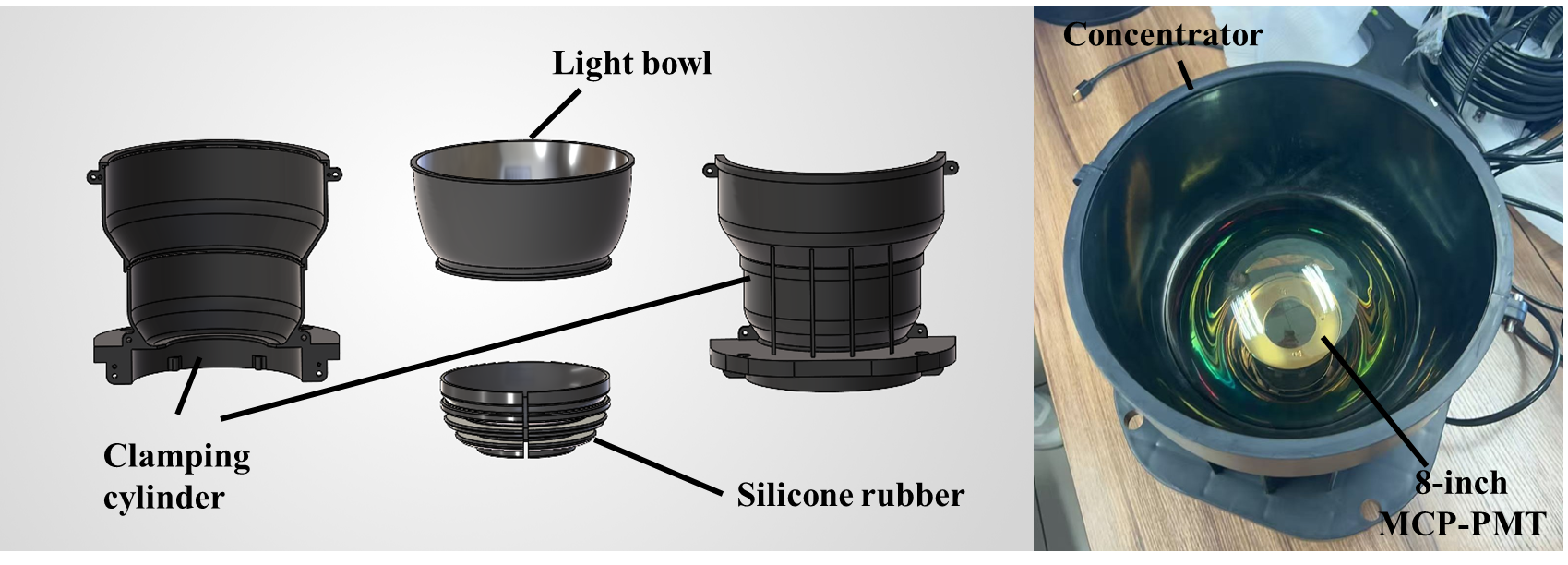}
    \caption{Schematic diagrams of the optimized clamping cylinder, silicone rubber ring, and light bowl, together with a photograph of the integrated PMT–light concentrator assembly.}
    \label{fig:concentraotr}
\end{figure}

In the previous design~\cite{concentrator2025}, only the mechanical stability of the PMT mounting was considered, resulting in a concentrator with a total weight of approximately 5~kg. The concentrator consists of three main components, as shown in Fig.~\ref{fig:concentraotr}:
\begin{itemize}
    \item  Light bowl, which is a curved aluminum-coated plastic structure, whose surface definition and selection of a 70° cutoff angle are based on our previous studies~\cite{concentrator2025,Zhi:2017tbk};
    \item Cylindrical plastic clamping structure that can be split in half along the midline, used to achieve a fixed connection between the PMT and the light bowl and to connect with the PMT support steel plate, thereby enabling orderly arrangement of the PMTs within the detector;
    \item  Low-background silicone rubber ring, used to provide soft contact between the PMT and the plastic clamping structure, making installation more stable and safer.
\end{itemize}

\begin{figure}
\centering
\includegraphics[width=0.85\linewidth]{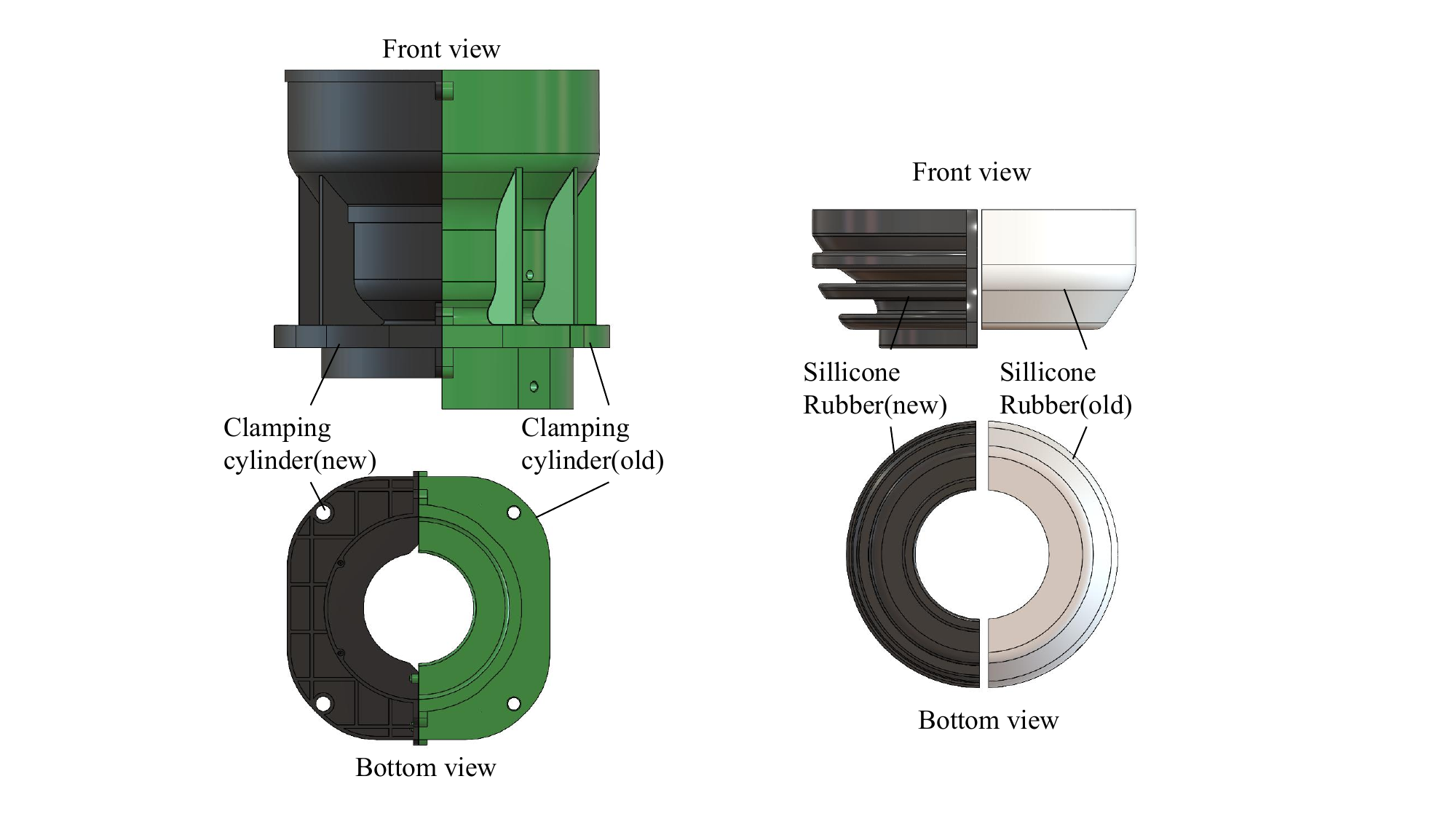}
\caption{The left panel presents an overall schematic comparison of the cylindrical plastic clamping structure before and after weight reduction, where the left (black) and right (green) sides show the optimized and original designs, respectively. Compared with the original design, the optimized version eliminates redundant lateral reinforcing ribs, incorporates a hollowed-out structure, and reduces the overall wall thickness. The right panel shows detailed schematics of the silicone rubber ring, where the left (black) and right (white) sides show the optimized and original designs, respectively.}
\label{fig:con_old_vs_new}
\end{figure}

The weight-reduction effort was carried out systematically, taking into account the function and load requirements of each component. First, extensive cutouts were introduced in the clamping structure, and the number of reinforcing ribs was reduced, as some of the original ribs were found to be unnecessary. The structural strength around the screw joints was retained to ensure adequate mechanical integrity. These modifications achieved a substantial reduction in weight. In addition, grooves were introduced into the silicone rubber ring, and a softer silicone rubber was selected to further reduce its mass. The design modifications to each component are illustrated in Fig.~\ref{fig:con_old_vs_new}, while the mass comparison before and after weight reduction is presented in Table ~\ref{tbl:weight}. The mass of the light bowl remained unchanged because its thickness was already only 4~mm.

By optimizing the structure, the weight of a single concentrator has now been reduced to approximately 3 kg, achieving a weight reduction of about 50\%. 
For a detector equipped with 3,000 concentrators, this reduction corresponds to a total weight saving of approximately 7 tonnes, allowing the PMT support structure to be optimized accordingly. We also streamlined installation by using only six screws to secure the concentrator to the PMT, making the assembly simpler and more durable.
 
 \begin{table}
        \centering
        \caption{ Comparison of the masses of the old and new concentrator components, showing a reduction of approximately 2.5 kg in the total weight of each concentrator. } 
        \label{tbl:weight}
        \begin{tabular}{lccc}
        \toprule
         &\textbf{Half cylinder blocks} & \textbf{Silicone rubber rings}  & Light bowl\\
        \midrule
            $\mathrm{Old}$ & $1871$ g & $1060$ g &  $409$ g  \\
            $\mathrm{New}$ & $758$ g & $803$ g &  $409$ g\\

        \bottomrule
        \end{tabular}
        \end{table}

        \begin{table} 
        \centering
        \caption{Details of the molds used to fabricate the concentrator assembly components, with each mold paired with a dedicated injection molding machine. }
        \label{tab:model} 
        \begin{tabular}{lcccc}
        \toprule
         & \textbf{Size} & \textbf{Molding cycle} & \textbf{Lifespan} \\ 
        \midrule
        $\mathrm{Light~bowl}$ & $530*530*540$ (mm) & $250$ (s/unit) & $>200,000$ (units) \\
        $\mathrm{Clamping~ cylinder}$ & $550*500*520$ (mm) & $230$ (s/unit) & $>200,000$ (units) \\
        $\mathrm{Silicone~ rubber~ ring}$ & $350*300*320$ (mm)  & $430$ (s/unit)  & $>200,000$ (units) \\ 
        \bottomrule
        \end{tabular}
        \end{table}

\subsection{Mold Design and Fabrication}
We optimized the structural design of the concentrator so that it is not only lightweight and easy to install, but also, since both the light bowl and the clamping structure are made of plastic, features the feasibility of injection molding and modular mass production, which is crucial for large-scale production. 
Thanks to the aforementioned modular design with effective separation, block-wise production using molds has become possible.
    
\begin{figure}
    	\centering
        \includegraphics[width=0.3\linewidth]{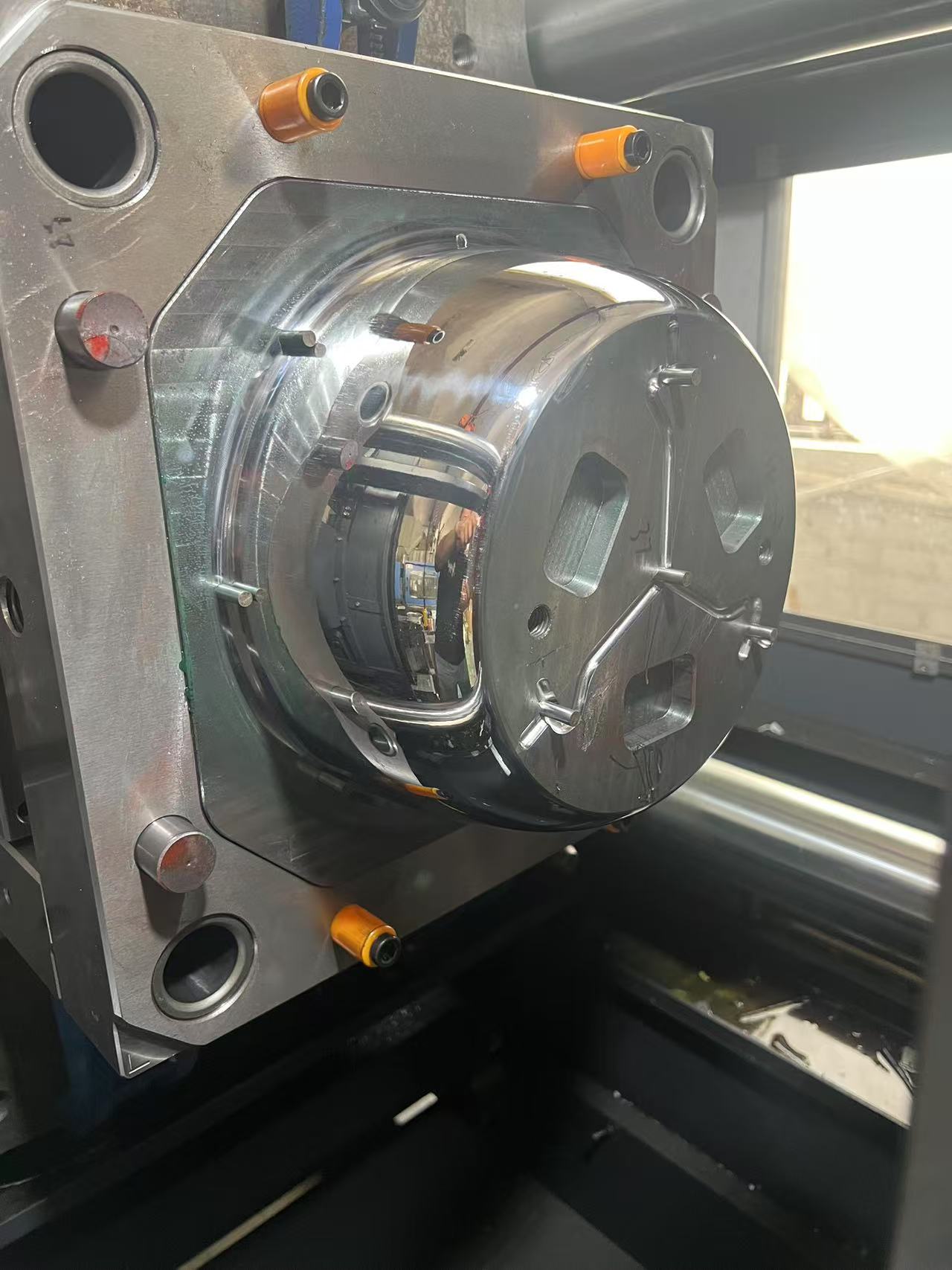}
    	\includegraphics[width=0.3\linewidth]{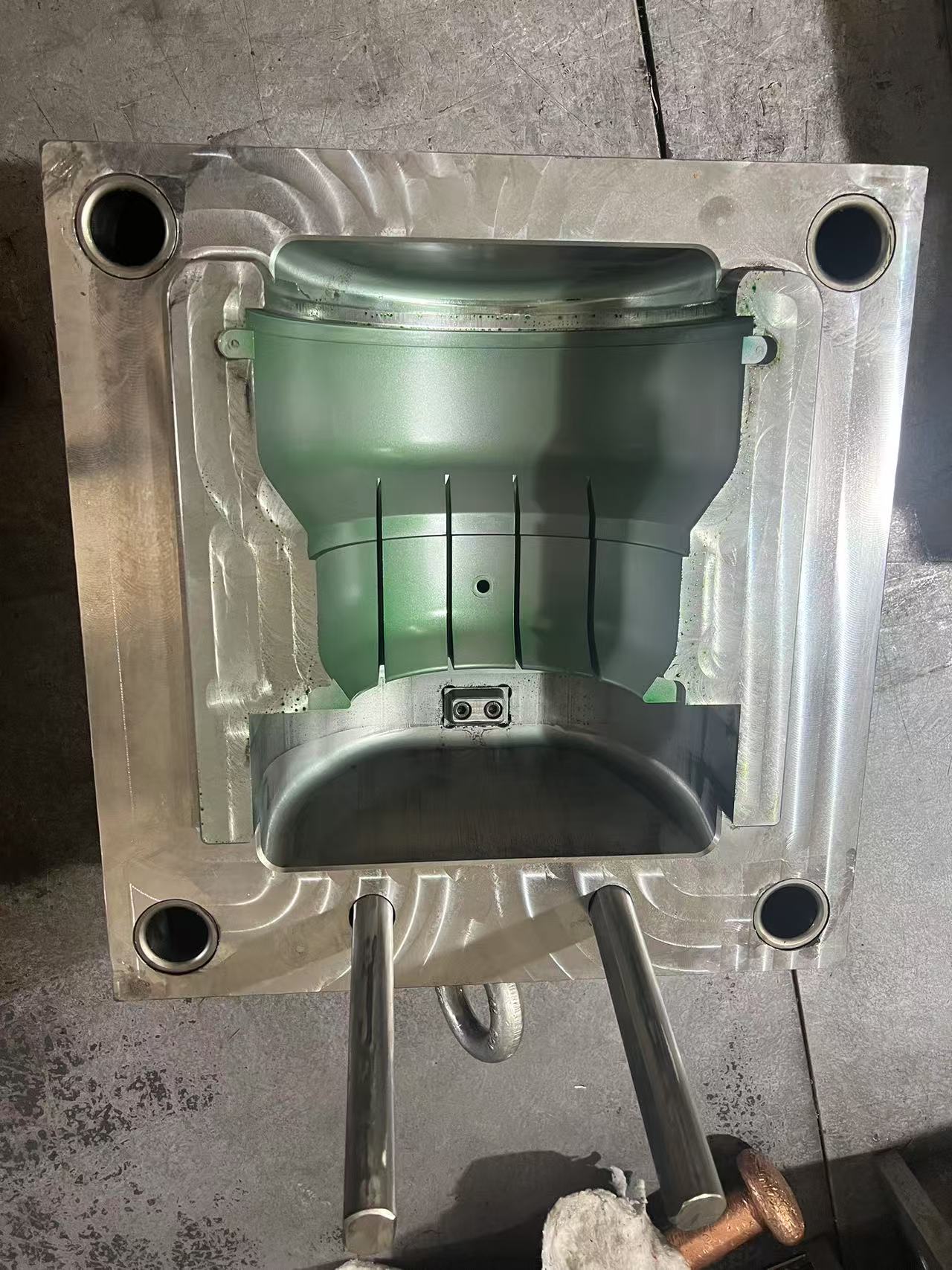}
    	\includegraphics[width=0.3\linewidth]{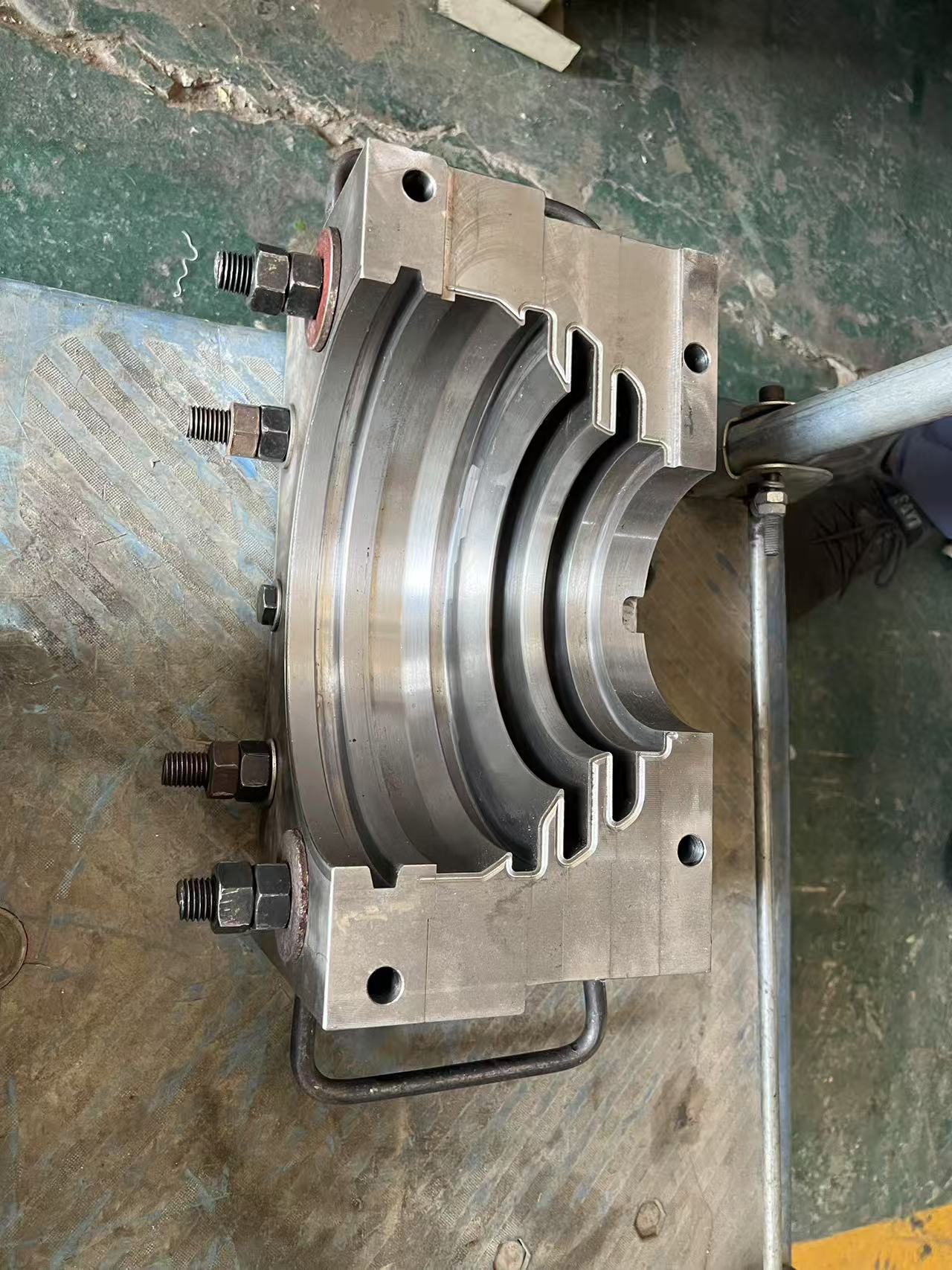}        
    	\caption{Photographs of the molds for the light bowl (left), clamping cylinder (middle), and silicone rubber ring (right).}  
    	\label{fig:mold_photo}
\end{figure}

All components are suitable for mass production through injection molding, which substantially reduces manufacturing costs and shortens production cycles. 
Dedicated molds and injection molding machines are used for each component. The molds are fabricated from 45\# and P20\# steels, with their detailed properties summarized in Table~\ref{tab:model}. 45\# steel offers good overall mechanical properties and is suitable for general structural components of the molds, whereas P20\# steel provides higher hardness, better wear resistance, and superior polishability, making it more suitable for the light-bowl mold, which requires a high-quality surface finish. 
Photographs of the molds are shown in Fig.~\ref{fig:mold_photo}.   

The injection molding process offers high repeatability, dimensional accuracy, and product consistency, ensuring that mass-produced concentrators meet the experimental requirements for both optical performance and mechanical dimensions. Moreover, injection molding readily accommodates complex geometries, minimizing the need for subsequent machining and additional assembly steps, thereby reducing labor costs. 

Compared with the previous custom-machining approach, this mass-production process not only significantly shortens the manufacturing time per concentrator but also provides a scalable manufacturing solution for future large-scale neutrino experiments. 
For quality control, dimensional inspections and surface quality checks are performed on the injection-molded components, while reflectance measurements are conducted on the coated light bowls to verify compliance with the design requirements. 
This concentrator is not only suitable for the JNE experiment but can also serve as a reference for other experiments and devices using the 8-inch MCP-PMT of GDB-6082.

\subsection{Selection of Low-Background Materials}
The JNE experiment aims to detect rare neutrino signals. Given the intrinsically low interaction rates of neutrinos, effective suppression of ambient radioactive backgrounds is essential to prevent these signals from being obscured. In our previous work, we identified several advantages of acrylonitrile butadiene styrene (ABS), highlighting its stable physical and chemical properties and its suitability for this application~\cite{concentrator2025, Zhang:2023ued}. 

In this study, a comprehensive radioactivity assessment was performed on several ABS variants to identify the most suitable material for low-background applications. The measurements were carried out using the GeTHU-I low-background counting system~\cite{Chen:2025djf}, which is equipped with a Canberra EGC40-195-R N-type U-style cold-finger high-purity germanium (HPGe) detector. The germanium crystal has a diameter of 59.9 mm, a length of 59.8 mm, and a mass of approximately 900 g. The detector has a relative efficiency of 40\%, a full width at half maximum (FWHM) energy resolution of 1.92 keV at the 1332 keV $\gamma$-ray line of $^{60}$Co, and a peak-to-Compton ratio of 61:1.

Three distinct ABS materials, namely ABS417, ABS757K, and a black ABS variant, were selected for radioactivity screening. The primary objective was to quantify the activities of key radionuclides in the $^{238}\mathrm{U}$ and $^{232}\mathrm{Th}$ decay chains, together with that of $^{40}\mathrm{K}$. These radionuclides are important sources of background in low-background experiments. The measured concentrations of uranium, thorium, and potassium in the three materials are summarized in Table~\ref{tbl:background}. For comparison, the radioactive background levels of the SNO concentrator~\cite{SNO-ABS} are also included in Table~\ref{tbl:background}. Based on these measurements, we selected ABS417 for the new concentrator because it showed the lowest overall radioactivity among the three candidate materials. Compared with the SNO concentrator material, ABS417 has a comparable \(^{238}\mathrm{U}\)  concentration and lower \(^{232}\mathrm{Th}\) and \(^{40}\mathrm{K}\) concentrations.  
        
\begin{table}[!htbp]
        \centering
        \caption{Comparison of uranium, thorium, and potassium concentrations in the three ABS materials and the SNO concentrator.}
        \label{tbl:background}
        \begin{tabular}{lcccc}
        \toprule
         &\textbf{SNO (ppm)} & \textbf{ABS417 (ppm)} & \textbf{ABS757K (ppm)} & \textbf{Dye ABS (ppm)} \\
        \midrule
            $\mathrm{^{238}U}$ & $0.006\pm0.015 $ & $0.0079 \pm 0.0032$ & $<0.0074$ & $0.0920 \pm 0.0056$ \\
            $\mathrm{^{232}Th}$ & $0.035\pm0.044 $ & $<0.0044$ & $<0.0071$ & $<0.0085$ \\
            $\mathrm{^{nat}K}$ & $60\pm30$ & $11.8 \pm 2.5$ & $23.3 \pm 3.6$ & $18.8 \pm 2.3$ \\
        \bottomrule
        \end{tabular}
\end{table}

    \subsection{Reflective coating}
    Aluminum has been widely demonstrated to be an effective material for reflective surfaces. The new concentrator adopts electron-beam evaporation deposition for coating the light bowl, a batch coating technique commonly used in industrial applications. 

\begin{figure}
    	\centering
    	\includegraphics[width=0.45\linewidth]{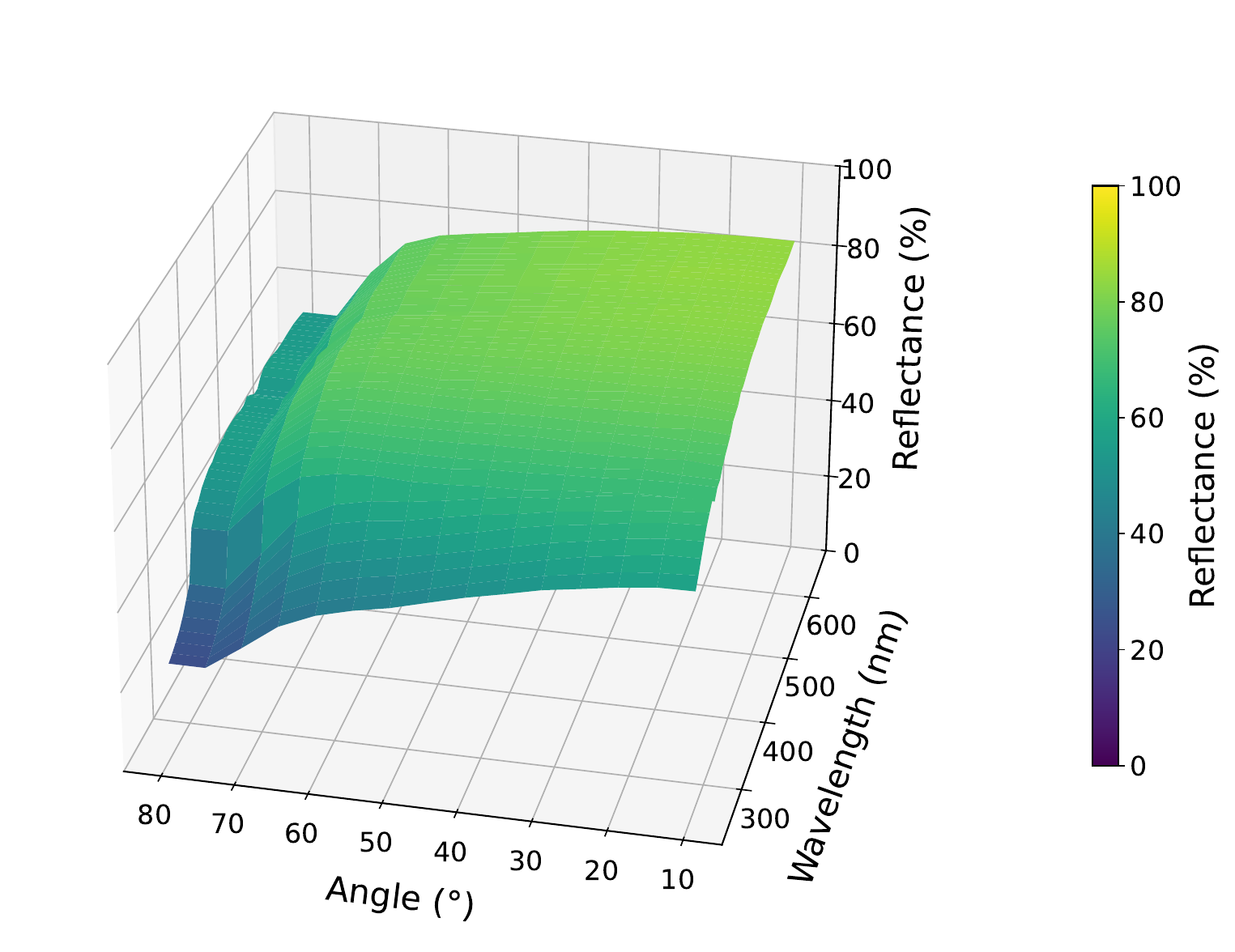}
    	\includegraphics[width=0.45\linewidth]{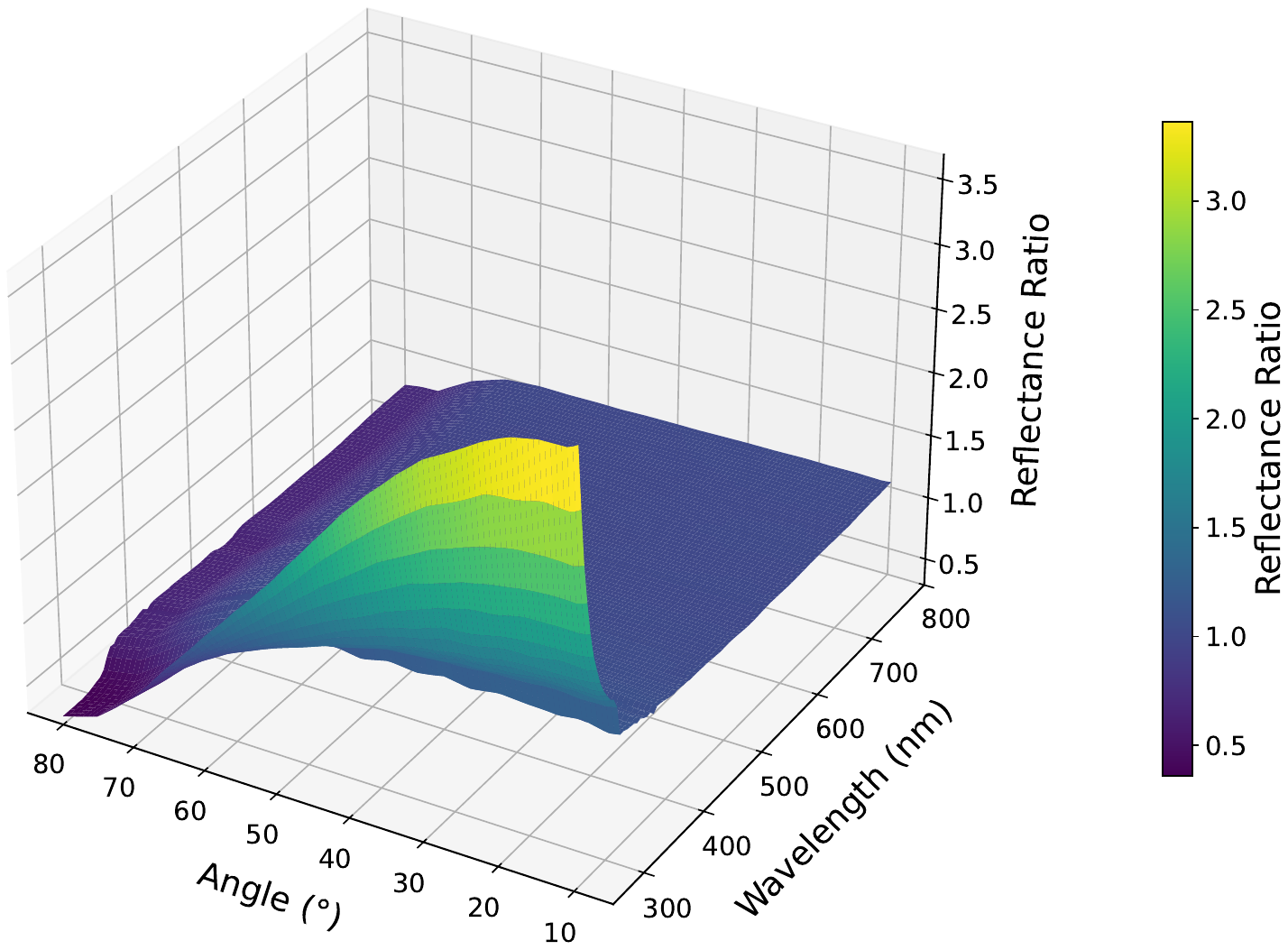}
    	\caption{The left panel shows the reflectance measured in air for companion glass slides coated with aluminum and a SiO$_2$ protective layer. The right panel shows the reflectance ratio of coatings with SiO$_2$ and UV protective layers.  The SiO$_2$-protected coating exhibits higher reflectance than the UV-film-protected coating, with the improvement being particularly pronounced at shorter wavelengths.}  
    	\label{fig:air_ref}
    \end{figure}

    The electron-beam evaporation coating begins with plasma cleaning, followed by the sequential deposition of a high-purity aluminum layer and a SiO$_2$ or UV protective layer. The aluminum deposition is performed in multiple steps to improve both adhesion and reflectivity. The aluminum layer is approximately 160 nm thick to minimize the effects of small-scale surface irregularities on reflectance, while the SiO$_2$ or UV protective layer has a thickness of approximately 30 nm. Companion glass slides are coated simultaneously for subsequent optical characterization, and reflectance measurements are performed using these slides. The wavelength- and incidence-angle-dependent reflectance of the concentrator coatings with UV and SiO$_2$ protective layers is measured in air and compared. The results are presented in Fig.~\ref{fig:air_ref}, showing that the coating with SiO$_2$ achieves higher reflectance, particularly at shorter wavelengths. This is because the UV film absorbs ultraviolet light, whereas the SiO\(_2\) protective layer allows more ultraviolet light to be reflected. In this work, we further investigate and compare the optical performance of the concentrator in air and water.

\begin{figure}
    	\centering
    	\includegraphics[width=0.45\linewidth]{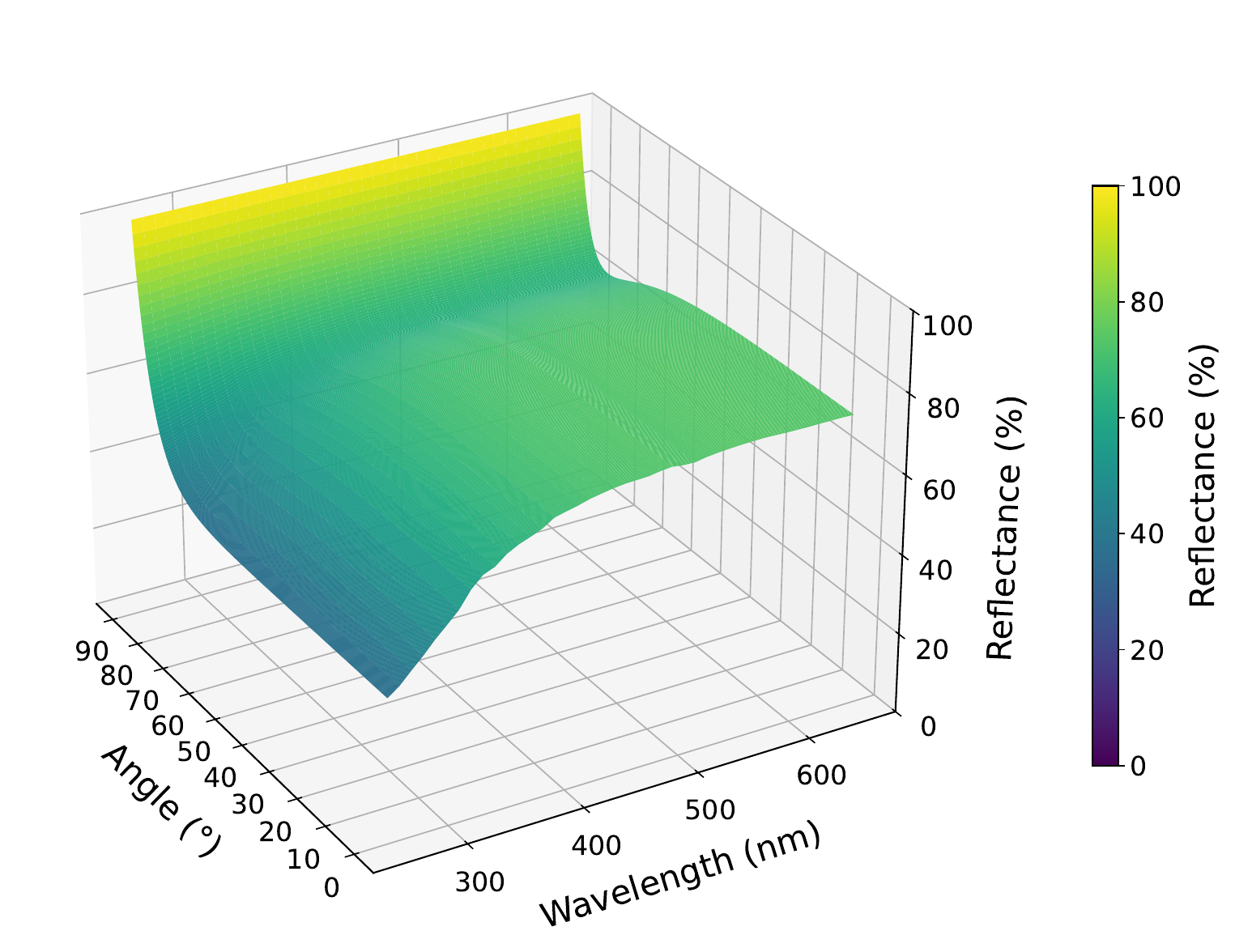}
    	\includegraphics[width=0.45\linewidth]{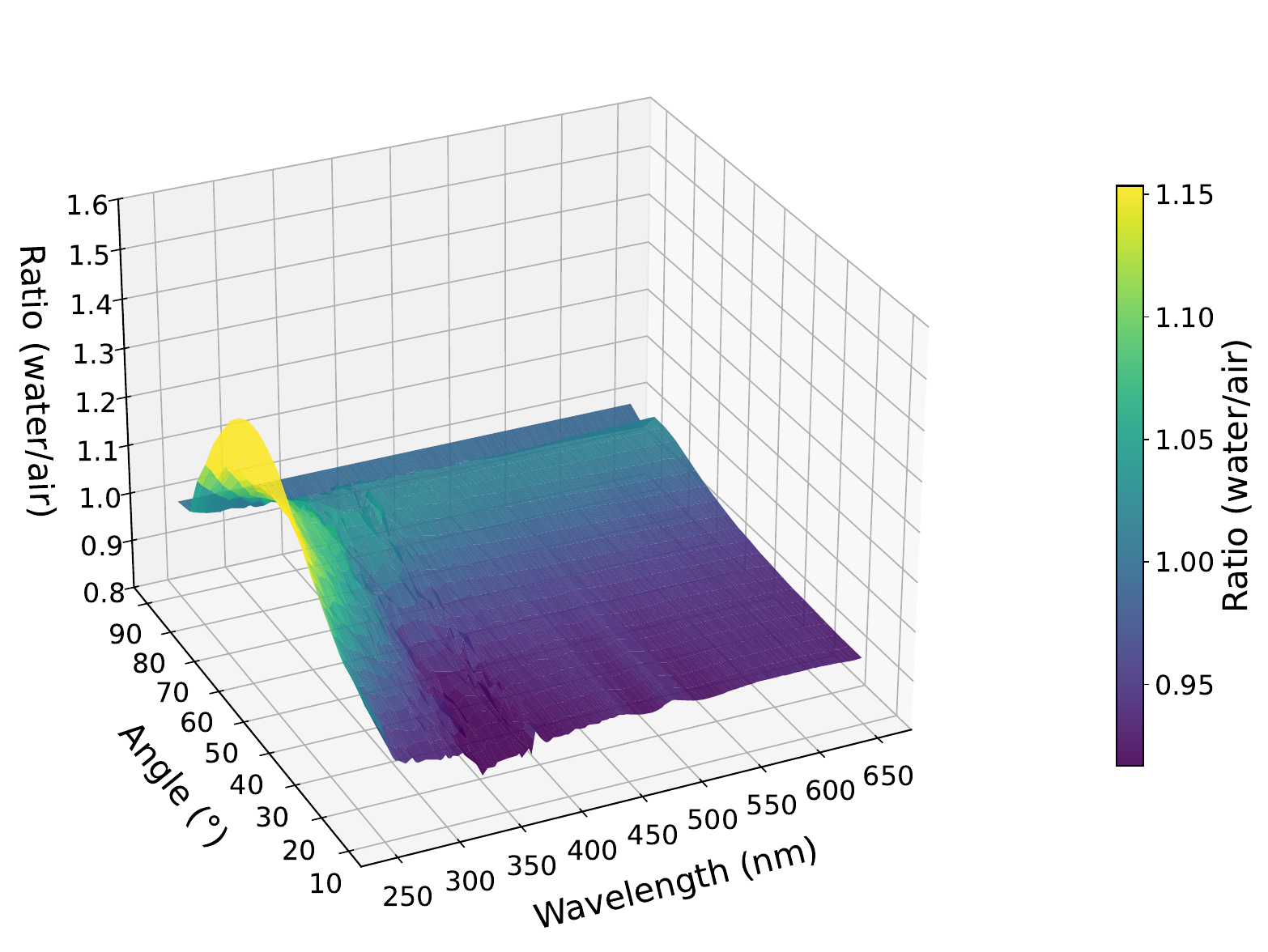}
    	\caption{The left panel shows the calculated reflectance in water for the aluminum coating with a SiO$_2$ protective layer. At grazing incidence ($\theta_i=90^\circ$), the reflectance is set to unity, as dictated by the Fresnel equations. The right panel shows the ratio of the reflectance in water to that in air. }  
    	\label{fig:water_ref}
    \end{figure}

    The reflectance of the coating in water was calculated using its complex refractive index. At each wavelength $\lambda$, the complex refractive index $\tilde n(\lambda)=n(\lambda)+i\kappa(\lambda)$ was first determined by a least-squares fit of the angle-resolved specular reflectance measured in air to the Fresnel model. The reflectance in water was then calculated using the same complex refractive index, with water as the incident medium. For an interface between an incident medium with refractive index $n_i$ and an absorbing medium with complex refractive index $\tilde n$, the complex angle of refraction obeys Snell's law, 
    \begin{equation}
      \sin\theta_t=\frac{n_i}{\tilde n}\sin\theta_i,
      \qquad
      \cos\theta_t=\sqrt{1-\sin^2\theta_t},
    \end{equation}
    and the amplitude reflection coefficients for $s$- and $p$-polarized light are given by 
    \begin{equation}
      r_s=\frac{n_i\cos\theta_i-\tilde n\cos\theta_t}
              {n_i\cos\theta_i+\tilde n\cos\theta_t},
      \qquad
      r_p=\frac{\tilde n\cos\theta_i-n_i\cos\theta_t}
              {\tilde n\cos\theta_i+n_i\cos\theta_t},
    \end{equation}
    so that the unpolarized reflectance is
    \begin{equation}
      R(\theta_i)=\frac{1}{2}\left(|r_s|^2+|r_p|^2\right).
    \end{equation}
    Evaluating Eq.~(3) over the incident angle range $\theta_i\in[0^\circ,90^\circ]$ and the wavelength range $\lambda\in[250,650]\,\mathrm {nm}$, corresponding to the spectral range in which the PMT quantum efficiency is nonzero, yields the in-water reflectance used in this work, as shown in Fig.~\ref{fig:water_ref}.  The reflectance in water is generally slightly lower than that in air, except over a limited range of shorter wavelengths. 
    
    \subsection{Aging Test}\label{sssc:life test}
   To assess the long-term structural reliability of the light concentrators, two assemblies were subjected to accelerated aging and mechanical load-bearing tests.  With an assumed ambient operating temperature of 18 °C, the aging temperature was set to 85 °C based on the Arrhenius equation, with an aging duration of approximately 20 days corresponding to a simulated service lifetime of 10 years. The aging tests were performed in ultrapure water. Simultaneously, mechanical strength tests were conducted by applying a load equivalent to 1.5 times the assembly's self-weight.  Neither assembly exhibited any visible damage under the applied test conditions, indicating that both maintained their structural integrity after simulated long-term aging. The tests were conducted primarily using a programmable constant-temperature and humidity chamber and a computer-controlled electronic universal testing machine.
    
     \section{Experimental Setup and Methodology} 
     \label{sec:facility}
    The new coating process and the adoption of injection molding, together with the lack of underwater measurements under realistic operating conditions in our previous study, necessitated a reevaluation of the light concentrator's performance in both air and water. To this end, the performance of the light concentrator produced using injection molding was evaluated in both air and water using the test system and methodology developed in our previous study~\cite{concentrator2025}. The experimental setup consists of four main components: a dark box, a light source system providing four selectable wavelengths, an electronic readout system, and a computer-based control system for coordinating all components. 
    
\begin{figure}
            \centering
            \includegraphics[width=0.6\linewidth]{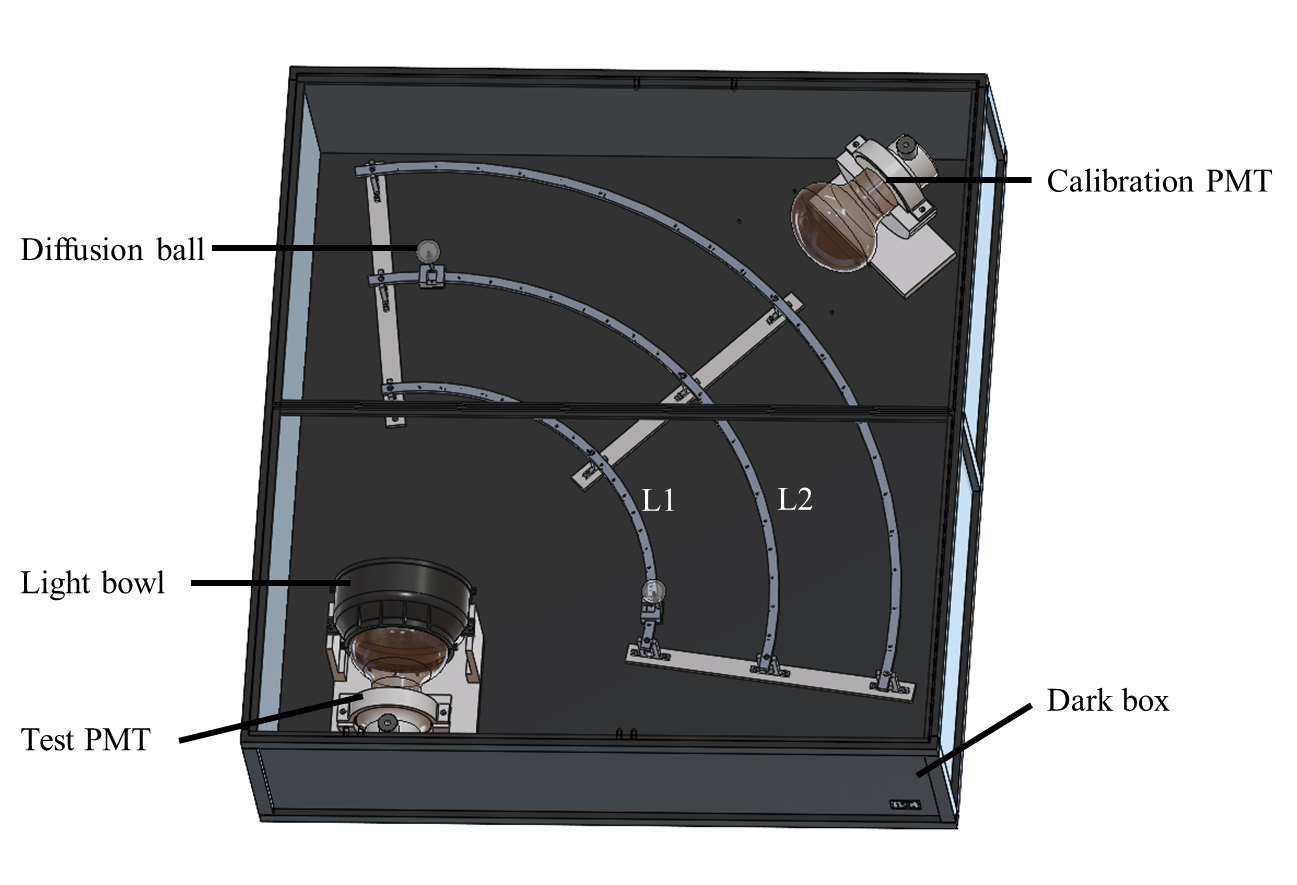}
            \caption{3D schematic of the experimental dark box and its internal structure.}
            \label{fig:DarkBox}
        \end{figure}

    The dark box as shown in Fig.~\ref{fig:DarkBox}, measuring 1.53 × 1.43 × 0.37 m$^3$ and constructed from 1-cm-thick frosted black acrylic panels, shields the experimental setup from external light to ensure measurement accuracy. Its base is equipped with three quarter-circular rails sharing a common center at the aperture of the light bowl. Two of these rails are used in the measurements (L1: $R = 50$ cm; L2: $R = 75$ cm), while the innermost rail is redundant and not used in the tests. Stainless steel supports are used to maintain the light source at the same height as the center of the light bowl.

    The light source system consists of LEDs with four different central wavelengths (365, 415, 465, and 480 nm; FWHM of approximately 10–20 nm), a signal generator operating at a pulse frequency of 100 kHz, a controller, and a 5-cm-diameter PTFE light diffusion sphere. The LEDs are driven by pulses with optimized duty cycles ranging from 0.2\% to 3.5\%. The emitted light is transmitted through a single-mode optical fiber to the PTFE sphere, which provides uniform light emission. A trigger signal is simultaneously generated by the signal generator when the light is emitted. 
    
    The experiment employs two 8-inch MCP PMTs (GDB-6082), positioned at two diagonally opposite corners of the dark box. One PMT serves as the test unit, while the other is used for calibration. The performance of the light concentrator is evaluated by comparing the response of the test PMT with and without the concentrator installed. Further details of the experimental setup can be found in Ref.~\cite{concentrator2025}. 
    
In this work, the readout electronics were upgraded to the PDS1500 waveform digitization system developed at Tsinghua University~\cite{YANG2027172214}. The system provides 64 readout channels, each with a 14-bit resolution and a sampling rate of 1~GSa/s. A common 50~MHz reference clock ensures synchronized sampling across all channels. Upon receiving a global trigger, the system records a 1000~ns waveform per channel, including 100~ns of pre-trigger and 900~ns of post-trigger data. The waveforms are transmitted to the host server via optical fibers and a PCIe interface. Compared with the previously used CAEN V1751 system, the PDS1500 improves the effective number of bits (ENOB) from 9.0 to 10.6 and reduces the baseline noise to approximately one-third after amplitude normalization. The inter-channel timing drift is limited to approximately 0.3~ns across multiple power cycles, demonstrating good timing stability.

\section{Data Analysis} \label{sec:analysis}
    Two experimental environments, air and water, were established to evaluate the performance of the light concentrator. The air test was primarily conducted to verify the stability of the experimental setup and reproduce the previously measured concentrator performance, ensuring consistency with the results obtained in our earlier study.  The water test, which more closely mimic the actual operating conditions of the concentrator, constitutes the main part of this study.
    
    \subsection{Analysis and Results}
    
   In our previous study, a custom-designed concentrator was tested in air at four distinct wavelengths. In the present study, the same experimental setup and data analysis methodology are employed to demonstrate that the injection-molded concentrator achieves performance comparable to that of the previous custom-designed prototype. 

\begin{figure}
    			\centering
    			\includegraphics[width=0.48\textwidth]{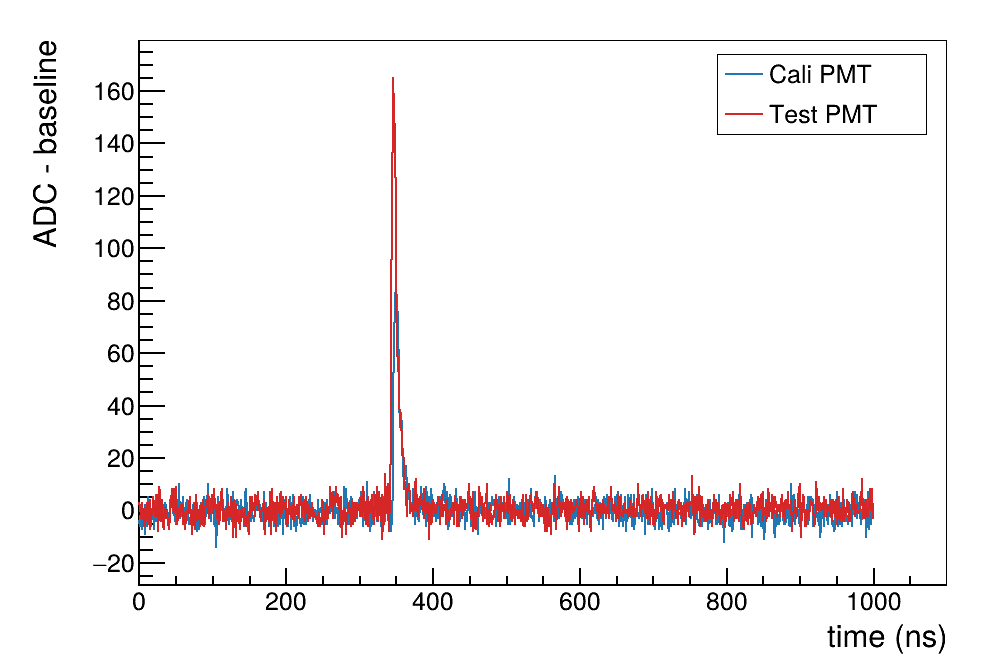}
                \hfill
    			\includegraphics[width=0.48\textwidth]{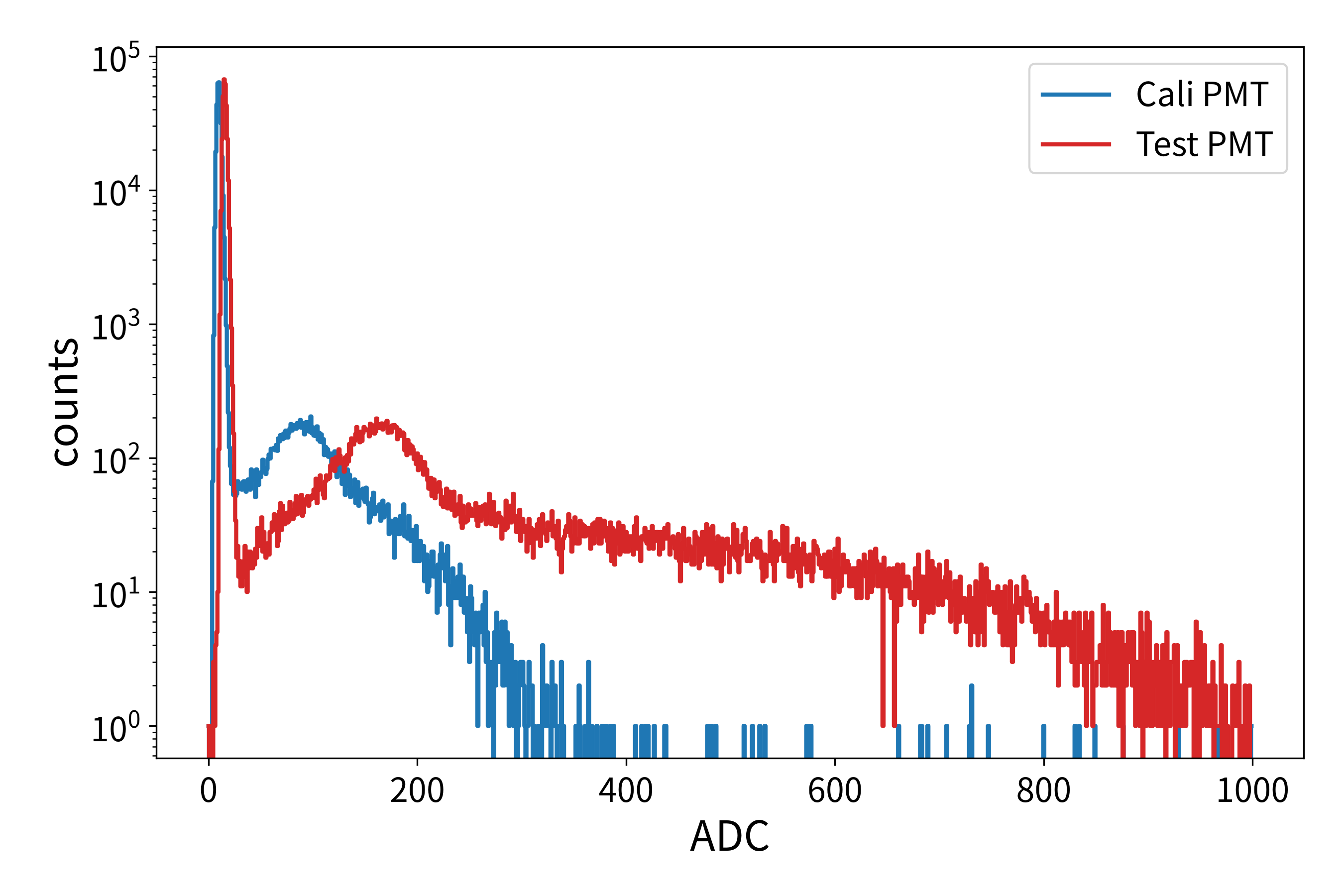}
    			\caption{Left: Typical waveforms recorded by the calibration and test PMTs during a representative data-taking run.
                Right: Photoelectron peak amplitude distributions of the two PMTs, with blue and red representing the calibration and test PMTs, respectively. }  
    			\label{fig:OriginalWave}
    		\end{figure}

   The left panel of Fig.~\ref{fig:OriginalWave} shows typical waveforms recorded by the calibration and test PMTs within a $1~\mu\mathrm{s}$ acquisition window at a sampling rate of 1~GSa/s. After baseline subtraction, the amplitudes and arrival times of individual photoelectron peaks are extracted. A noise pedestal is evident in the waveform amplitude distribution, as shown in the right panel of Fig.~\ref{fig:OriginalWave}, and contributes as the background noise. To suppress this contribution, we apply an amplitude threshold of $\mu_\mathrm{ped} + 5\sigma_\mathrm{ped}$, where $\mu_\mathrm{ped}$ and $\sigma_\mathrm{ped}$ are determined from a Gaussian fit to the amplitude distribution below 50 ADC counts. 
   
\begin{figure}
			    \centering

			        \includegraphics[width=0.48\textwidth]{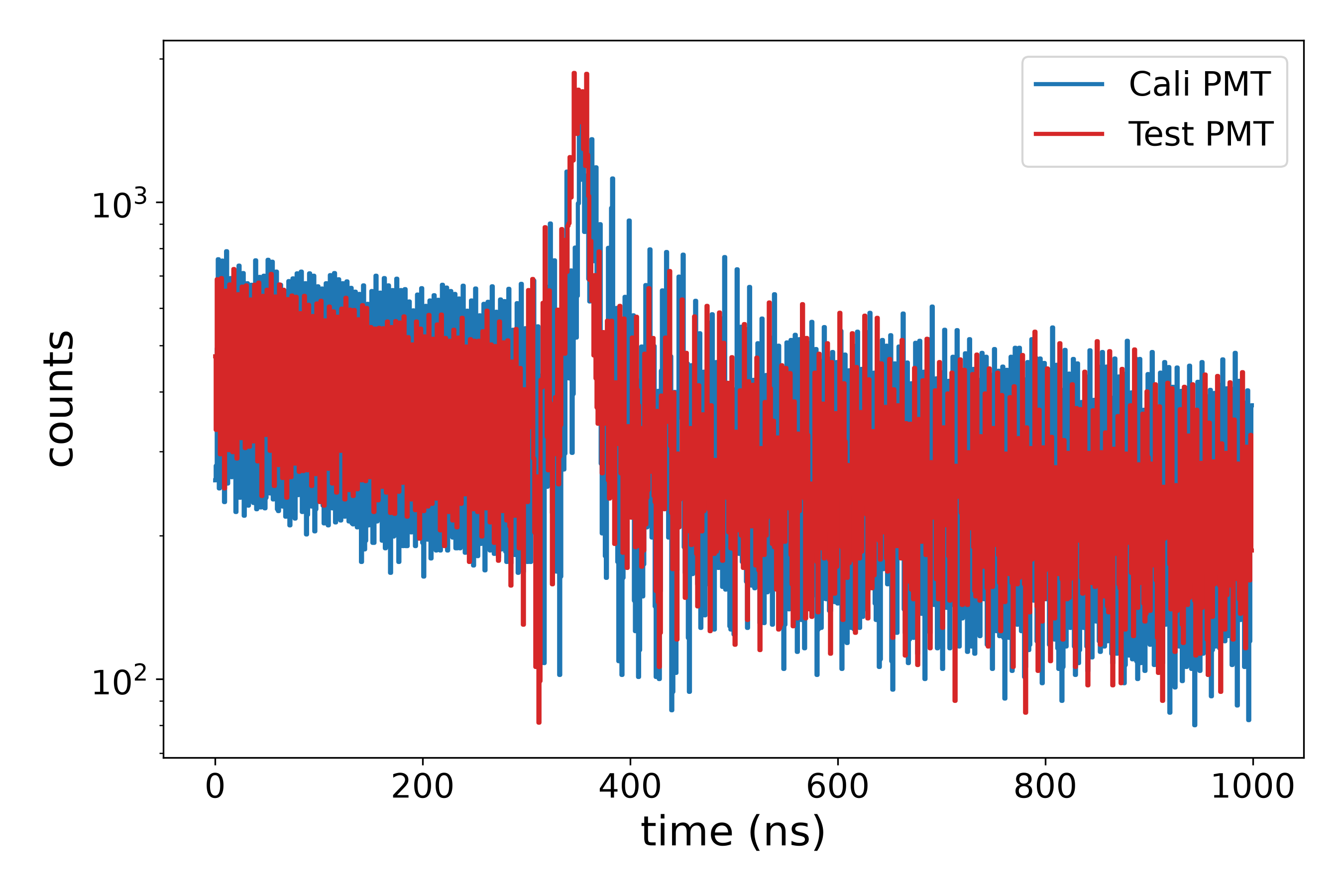}
                    \hfill
			        \includegraphics[width=0.48\textwidth]{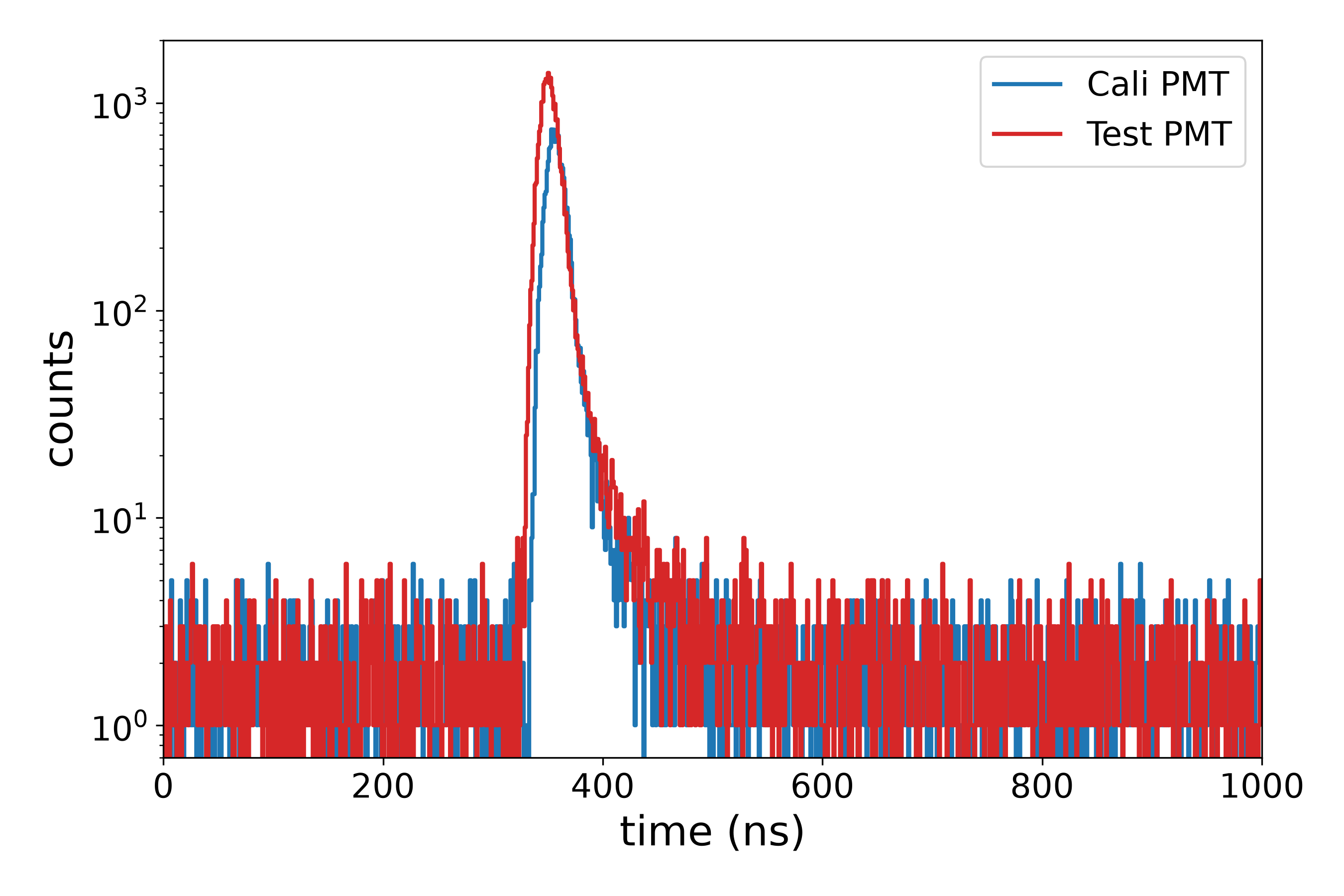}
			        \caption{Time distributions of photoelectron peaks from the calibration and test PMTs before (left) and after (right) pedestal cuts with a representative data-taking run. Blue and red represent the calibration and test PMTs, respectively.}  
			        \label{fig:WaveformA}
			\end{figure}

   The resulting arrival-time distribution of photoelectron peaks, shown in the right panel of Fig.~\ref{fig:WaveformA}, is fitted with a Gaussian function, $G(t_\mathrm{signal}, \sigma_\mathrm{signal})$, to define the signal window as $[t_\mathrm{signal} - 5\sigma_\mathrm{signal}, t_\mathrm{signal} + 5\sigma_\mathrm{signal}]$. The nonzero hits within this window are counted, and the dark-noise contribution is subtracted using sideband estimates outside of the signal window. Compared with the time distribution before the pedestal cut, shown in the left panel of Fig.~\ref{fig:WaveformA}, the pronounced slope is eliminated, resulting in a flatter and more uniform distribution in the sideband. 

   The concentrator factor was determined using the same method as in our previous work~\cite{concentrator2025}. The trigger ratio $R$ was calculated as the number of hits within the signal window, after subtracting the dark-noise contribution estimated from the dark count rate (DCR) in a noise-only region, divided by the total number of observations. The mean number of photoelectrons, $\lambda$, was then derived from $R$ assuming Poisson statistics. To account for fluctuations in the light source intensity, the photoelectron ratio, $\eta \equiv \lambda_\mathrm{test}/\lambda_\mathrm{calib}$, was used, where $\lambda_\mathrm{test}$ and $\lambda_\mathrm{calib}$ denote the mean numbers of photoelectrons detected by the test and calibration PMTs, respectively. The concentrator factor, defined as $\eta^\mathrm{con}/\eta^\mathrm{bare}$, quantifies the enhancement in detection efficiency for photons provided by the concentrator, where $\eta^\mathrm{con}$ and $\eta^\mathrm{bare}$ denote the photoelectron ratios measured with and without the concentrator, respectively. 

\begin{figure}
          \centering
          \includegraphics[width=0.8\linewidth]{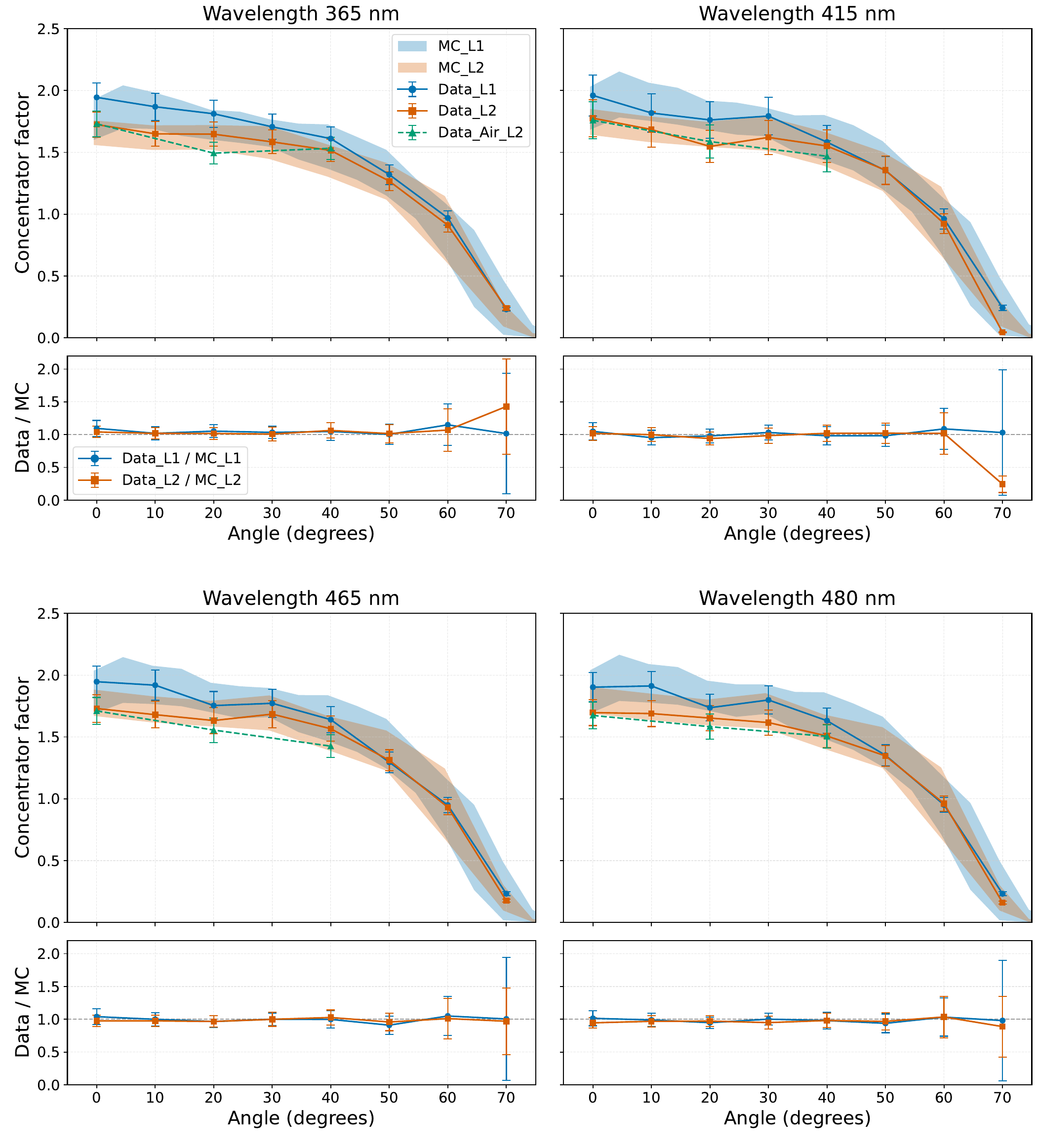}
          \caption{ Angular dependence of the concentrator factors measured in water and predicted by MC simulation for rails L1 and L2 at four wavelengths. The top-left, top-right, bottom-left, and bottom-right panels correspond to 365, 415, 465, and 480 nm, respectively. The error bars and uncertainty bands represent the total uncertainties, including both statistical and systematic contributions. Measurements in air along rail L2 are also shown for comparison. }
          \label{fig:factor}
        \end{figure}

   The concentrator factors measured in air with the new concentrator are consistent with those obtained using the previous prototype. To avoid redundancy and maintain conciseness, only the air measurement results obtained using the L2 rail are presented in Fig.~\ref{fig:factor}, together with the water measurement results. The concentrator factor measured in water is almost the same with that measured in air, with an overall difference of less than 5\%.  

    \subsection{Monte Carlo Simulations}
   A Monte Carlo (MC) simulation was performed to investigate the optical behavior of the concentrator and to validate the optical model through comparison with experimental measurements. The MC geometry and configuration were designed to reproduce the actual experimental setup. The measured and calculated reflectance of the aluminum coating was incorporated as an input parameter in the simulation for air and water, respectively. To better reproduce the experimental conditions, the reflectance of the interior surfaces of the dark box was varied from \(0\) to \(5\%\), and the resulting variations in the concentration factor were taken as systematic uncertainties. 

    The experiment comprises two test configurations: one in air and the other in water, both of which are reproduced in the MC simulation. Owing to experimental constraints, the dark box could not be fully submerged in the water test. Instead, water was filled into the dark box, leaving an air gap of approximately 3 cm at the top. When photons propagate upward from the water, partial reflection may occur at the water–air interface. To account for this effect, the MC geometry includes a 3-cm-thick air layer at the top of the dark box, while the remaining volume is filled with water.
    
    The simulated concentrator factors are consistent with the experimental measurements, which are shown in Fig.~\ref{fig:factor}, while the air results are omitted to avoid repetition. 
        
    \subsection{Systematic uncertainty}

   The uncertainty associated with variations in the size of the diffusion sphere was evaluated in our previous study and is assumed to remain unchanged in the present analysis. An additional source of systematic uncertainty arises from the insufficient rigidity of the PMT support, which can cause axial displacements of both the PMT and the light concentrator from their nominal positions. To quantify this uncertainty, we repeatedly disassembled and reassembled the PMT and the light concentrator, varying their axial positions by up to \(\pm1~\mathrm{cm}\), and evaluated the resulting variations in the measured concentration factor. The results are summarized in Table~\ref{tbl:error_cehck}.
    
    
    \begin{table}
        \centering
        \caption{Summary of the systematic uncertainties considered in this experiment. The second column lists the uncertainty evaluated in our previous study, arising from the diameter of the diffusion sphere, while the installation uncertainty in the third column comprehensively accounts for both PMT positioning and light concentrator installation. The total systematic uncertainty given in the last column is calculated by adding the individual contributions in quadrature.  }
        \label{tbl:error_cehck}
        \begin{tabular}{lcccc}
        \toprule
         \textbf{Wavelength (nm)} &\textbf{Diameter} & \textbf{Installation} & \textbf{Total} \\
        \midrule
            $\mathrm{365}$ & $3.8\%$ & $4.4\%$   & $5.8\%$\\
            $\mathrm{415}$ & $6.1\%$ & $5.7\%$   & $8.4\%$\\
            $\mathrm{465}$ & $4.9\%$ & $4.0\%$   & $6.3\%$\\
            $\mathrm{480}$ & $4.9\%$ & $3.6\%$   & $6.1\%$\\
        \bottomrule
        \end{tabular}
    \end{table}
    The statistical and systematic uncertainties for each data point are combined in quadrature and propagated to the concentration factors shown in Fig.~\ref{fig:factor}, following the same procedure as in our previous study. The concentration factor is approximately 1.8 at normal incidence and decreases monotonically with increasing incidence angle, reaching approximately 1.0 at \(60^\circ\). This trend is consistent with the geometric collection efficiency of the light concentrator and is well reproduced by the MC simulation. The total MC uncertainty is obtained by combining the uncertainties from previous studies in quadrature with the contribution from uncertainty in the dark box reflectance. The data-to-MC ratio is consistent with unity, with uncertainties increasing at larger incidence angles.  

    \subsection{Concentrator Factor under Parallel Illumination} 
\begin{figure}
            \centering
            \includegraphics[width=0.85\linewidth]{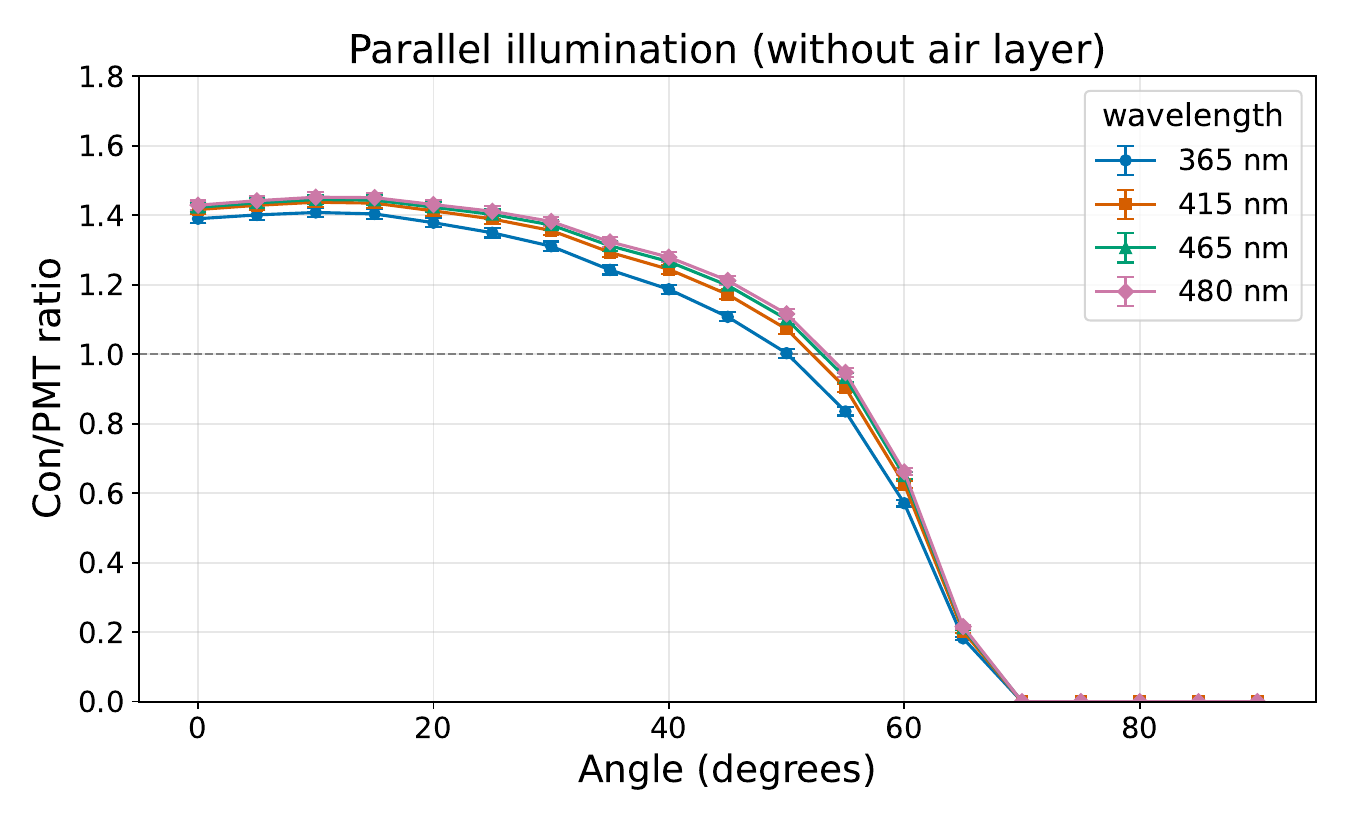}
            \caption{Angular Dependence of the Concentrator Factor under Parallel Illumination.}
            \label{fig:angular_response_parallel}
        \end{figure}

   To eliminate geometric effects, we also performed a simulation to determine the concentrator factor under parallel illumination in water. The angular dependence of the concentrator factor is shown in Fig.~\ref{fig:angular_response_parallel}. The light collection efficiency increases by more than 40\% for incidence angles below $20^\circ$. Assuming that the energy resolution is dominated by photon-counting statistics and therefore scales approximately as $1/\sqrt{N_{\mathrm{pe}}}$, where $N_{\mathrm{pe}}$ is the number of detected photo-electrons, this enhancement corresponds to an improvement of approximately 15\% in energy resolution for events near the center of the JNE 500-ton detector, where photons are expected to arrive at the concentrator with nearly parallel trajectories.  

\section{Conclusion}\label{sec:conclusion}
We have successfully developed an injection-molded light concentrator for the JNE experiment and conducted a comprehensive evaluation of its performance. Building on the original design, the mass of each concentrator has been reduced by about 2.5 kg, decreasing the load on the experiment's external support structure by approximately 50\%. 
Modular production of the molds has already been achieved, reducing manufacturing costs and improving product quality.
Low-radioactivity materials were selected to minimize the concentrator's contribution to the detector background. In addition, accelerated aging tests simulating 10 years of service were successfully completed, demonstrating the concentrator's ability to maintain its structural integrity under simulated long-term operating conditions. The concentration factor measured in air is consistent with that of the original design, whereas the value measured in water is slightly lower than that in air. These results demonstrate that the new design offers improved manufacturability, reduced weight and radioactive background, and enhanced long-term mechanical stability, while maintaining the light collection performance of the original design. The mass-produced concentrator is therefore suitable for large-scale deployment in future neutrino experiments.

\section* {Acknowledgments}
This work is supported in part by the Discipline Construction Fund of Shandong University, the Key Laboratory of Particle \& Radiation Imaging (Tsinghua University), and the CAS Center for Excellence in Particle Physics (CCEPP), the National Natural Science Foundation of China (Nos. 12127808, 12141503, and 11620101004), the China Postdoctoral Science Foundation (Certificate Number: 2024M751611), and the Ministry of Science and Technology of China (No. 2022YFA1604704). We thank the State Key Laboratory of New Ceramics \& Fine Processing of Tsinghua University for measuring the reflectivity of coated aluminum.  The authors gratefully acknowledge Orrin Science Technology and Jingyifan Co., Ltd. for their contributions to the engineering design and mold fabrication.

\bibliographystyle{unsrt}

\bibliography{cas-refs-kang}

\end{document}